\pdfoutput=1
\documentclass[letterpaper]{article}
\usepackage[preprint]{aaai2027}
\usepackage[hyphens]{url}
\usepackage{graphicx}
\usepackage{natbib}
\usepackage{caption}
\usepackage{booktabs}
\usepackage{array}
\usepackage{multirow}
\usepackage{amsmath}

\usepackage{amssymb}

\title{DramaFlow: A State-Driven Multi-Agent Pipeline \\ for Industrial Short-Drama Video Production}

\author{
Dong Xie\textsuperscript{\rm 1}\equalcontrib,
Jiaosai Li\textsuperscript{\rm 1}\equalcontrib,
Zhilan Yang\textsuperscript{\rm 1}\equalcontrib,
Jingkang Wang\textsuperscript{\rm 1}\equalcontrib,
Yuyao Kong\textsuperscript{\rm 1}\equalcontrib,
Haochen Zhao\textsuperscript{\rm 1}\equalcontrib, \\
Chen Zhu\textsuperscript{\rm 1},
Jian Peng\textsuperscript{\rm 1},
Liwei Qian\textsuperscript{\rm 1},
Xin Pei\textsuperscript{\rm 1}
}

\affiliations{
\textsuperscript{\rm 1}Baidu Inc., Beijing, China\\
\{xiedong04, lijiaosai, yangzhilan01, wangjingkang, kongyuyao, zhaohaochen,\\
zhuchen04, pengjian02, qianliwei, peixin\}@baidu.com
}

\newcommand{\system}{DramaFlow}
\newcommand{\risk}{\operatorname{Risk}}

\begin{document}

\maketitle

\begin{abstract}
Industrial short-drama production is turning to AI video generation for shorter shooting cycles, lower cost, and rapid creative iteration after script or market feedback. A release-ready episode, however, is not a collection of independent clips: existing workflows leave the production state --- who wears what, who stands where, and how the camera relates to them --- implicit in prompts, so acting drifts, adjacent shots fail to connect, and character, scene, and prop states cannot be controlled or updated once generation has started. We present \system{}, a state-driven multi-agent pipeline that manages this production state as an explicit, validated object rather than a side effect of prompt wording. Hierarchical long-term and short-term memories keep character identity, costume states, scene geometry, blocking, and camera history consistent and editable across shots, acts, and episodes. A ScripterModel trained on 6,600 script-to-storyboard pairs reverse-engineered from reviewer-approved production videos converts raw scripts into production-style storyboard language, and a spatial image-generation strategy renders the state into character, costume, scene, standing-layout, and transition references. Before any GPU cost is spent, a pre-generation validation module checks each proposed state transition and routes risky shots to rewrite, reference repair, variant fission, or a better-matched generator, keeping the state stable while camera language, blocking, and action vary under control. Under blinded production review by professional drama crew auditors, \system{}-generated episodes reach a 100\% Good Rate and a 40\% Perfect Rate. The deployed system architecture is dimensioned for a daily throughput of up to 10,000 short-drama episodes; a standard 60-second video costs approximately US\$10 with 30 minutes of end-to-end production time.
\end{abstract}

\begin{figure}[!t]
\centering
\includegraphics[width=0.88\columnwidth]{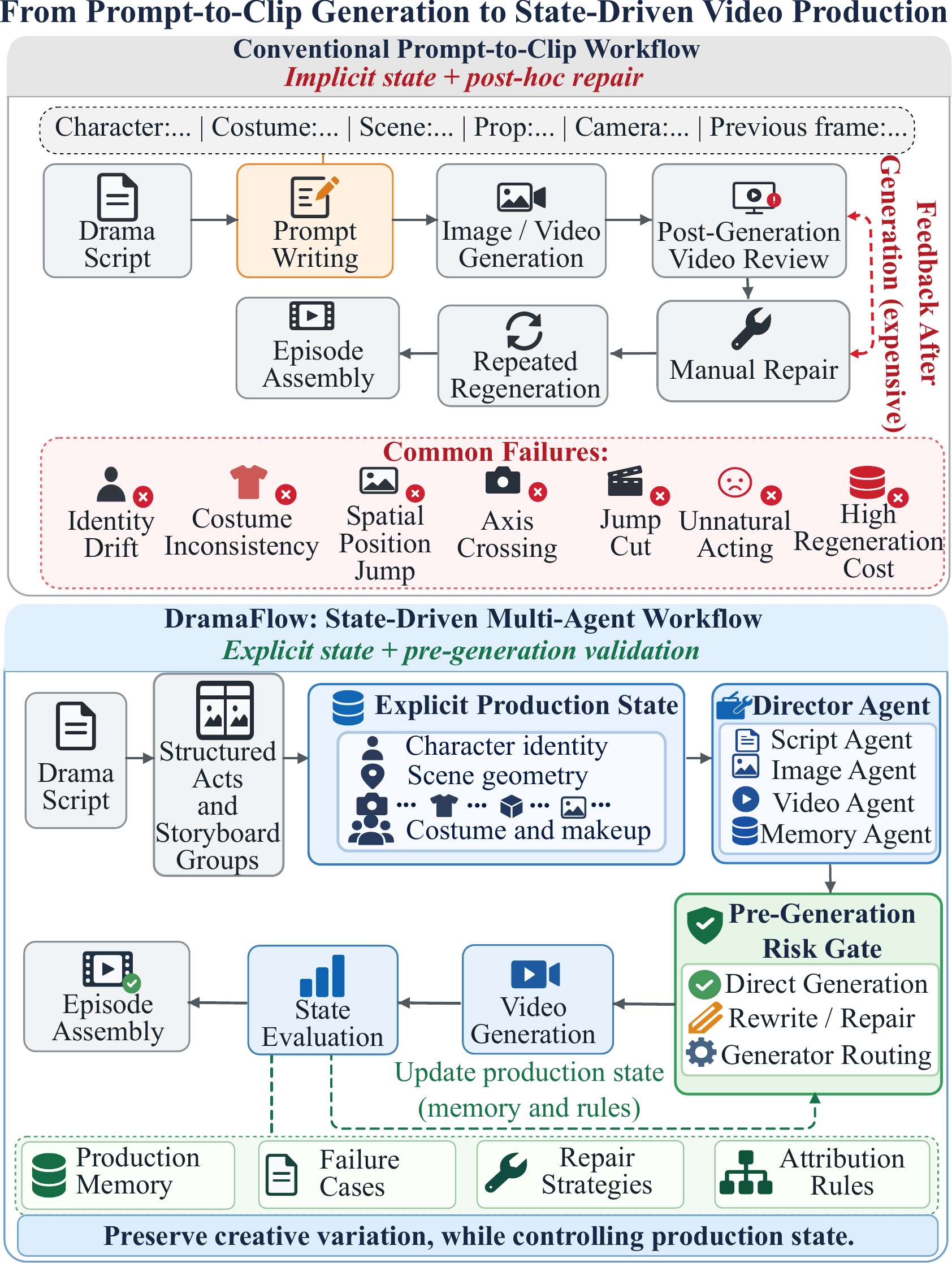}
\caption{Conventional prompt-to-clip generation versus \system{}. Top: prompt-to-clip workflows leave state implicit in prompts and rely on expensive post-generation review and repeated manual regeneration. Bottom: \system{} maintains an explicit production state across specialist agents, applies pre-generation risk gating and generator routing before video generation, and writes evaluated clip states back into production memory and rules.}
\label{fig:workflow-comparison}
\end{figure}

\section{Introduction}

Industrial short-drama production requires a sequence of coherent shots, not a collection of plausible clips.
Characters, costumes, scenes, props, camera axes, and emotional states must remain stable while the episode still varies its framing and action.
Story-level systems provide useful planning abstractions \citep{zhu2023moviefactory,lin2023videodirectorgpt,long2024videostudio,wu2025automatedmoviegenerationmultiagent,xu2025mmstoryagent}, but production state is often left implicit in prompts; the resulting failures are familiar in deployment: axis crossing, position jumps, costume drift, stiff acting, and repeated regeneration.

\system{} treats generation as a state-constrained production loop (Figure~\ref{fig:workflow-comparison}): a director agent coordinates memory, script, image, and video agents over explicit long-term and short-term state.
ScripterModel converts scripts into structured shot language, the image agent renders state into reference assets and standing layouts, and a pre-generation gate routes risky actions to rewrite, repair, or generator selection before video cost is paid; the observed clip then updates state for the next shot.

\begin{figure*}[t]
\centering
\includegraphics[width=0.98\textwidth]{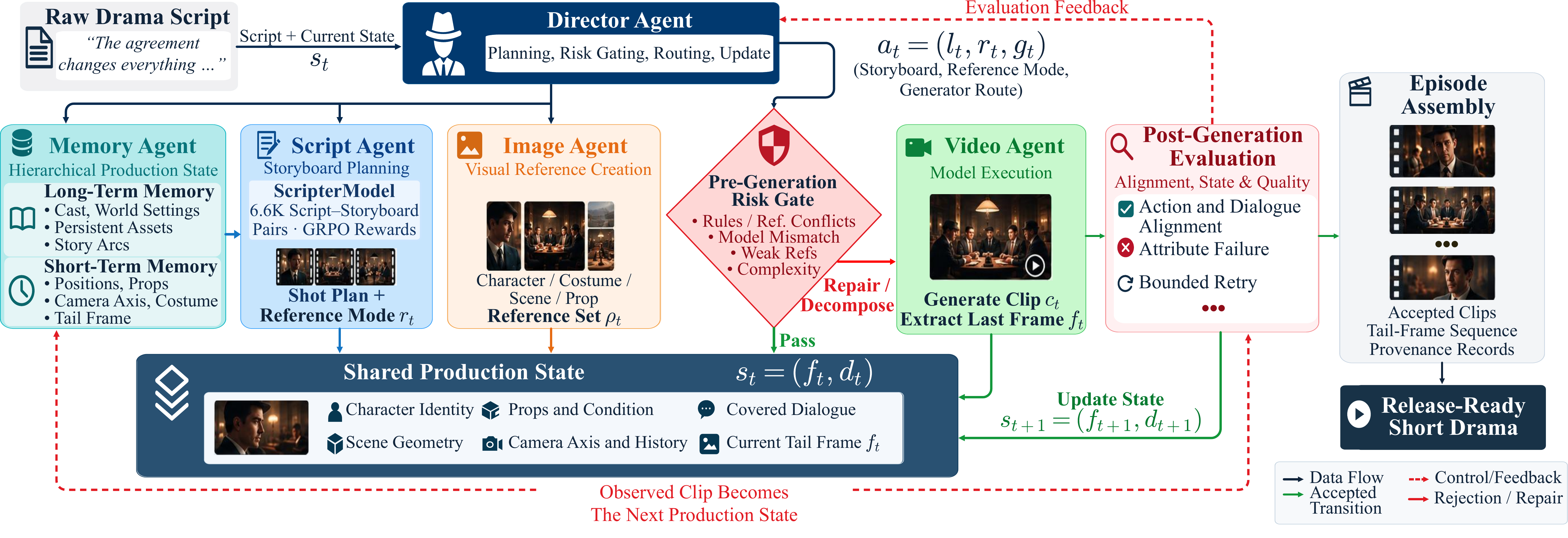}
\caption{Overall \system{} framework. Given a drama script and current shared production state, the director agent dispatches per-shot actions to four specialist agents; a pre-generation risk gate validates each action before video execution, a post-generation evaluation scores each clip, and observed outcomes update the state to the next step until the episode is assembled.}
\label{fig:framework}
\end{figure*}

The contributions are:
\begin{itemize}
    \item A hierarchical production memory separating cross-episode invariants from act- and shot-level states.
    \item A ScripterModel trained on 6,600 reverse-engineered production pairs with composite storyboard rewards.
    \item A spatial reference strategy rendering state into character, costume, scene, standing-layout, and transition assets.
    \item Pre-generation risk gating and routing for rewrite, repair, or variant fission, validated in blinded crew review and early workflows.
\end{itemize}

\section{Related Work}

\paragraph{Video Generation Models and Story-Level Systems.}
Frontier and open video models now produce clips of production-relevant quality \citep{brooks2024video,polyak2024movie,yang2025cogvideox,kong2024hunyuanvideo,wan2025wan}, and benchmark suites measure clip-level quality, temporal stability, and compositional alignment \citep{huang2023vbench,liu2023evalcrafter}.
On top of such models, story-level systems decompose narrative video into planning, asset preparation, and generation \citep{zhu2023moviefactory,lin2023videodirectorgpt,long2024videostudio,wu2025automatedmoviegenerationmultiagent,xu2025mmstoryagent}, with recent work strengthening cross-shot character identity \citep{atzmon2024multishot,xie2026cineagicharacterconsistentmoviecreation}.
\system{} treats the generators as an interchangeable execution layer selected per shot by cost- and capability-aware routing; what separates it from story-level systems is what persists after planning --- an explicit production state of characters, scenes, costume states, blocking, and camera history, validated before each shot, updated after it, and reused across acts and episodes.

\paragraph{LLM Multi-Agent Systems and Agent Memory.}
Role-based frameworks decompose workflows into specialist agents with explicit hand-offs \citep{hong2024metagpt,wu2023autogen}, and such frameworks have been deployed industrially for city-scale lane-level map generation \citep{xia2026mapagent} and educational video production \citep{yan2026lasev}.
On the memory side, LLM agents maintain retrieved or tiered memory \citep{park2023generativeagents,lewis2020rag} and convert failures or skills into reusable experience \citep{shinn2023reflexion,wang2023voyager}.
\system{} adopts the role decomposition and the failure-to-experience loop, but its memory is not conversational text: it is a schema-constrained, multimodal production state that every agent reads and writes, and that a director agent validates before GPU cost is spent.

\paragraph{State--Action Methods in Applications.}
Applied sequential decision systems rely on explicit state--action representations, from screen-level deep Q-networks \citep{mnih2015dqn} to grandmaster StarCraft II coordination \citep{vinyals2019alphastar}.
Our earlier multi-agent reinforcement learning studies investigated structured state representations with curriculum transfer in micromanagement \citep{xie2019deep}, cooperative policy control in unstable environments \citep{xie2019comprehensive}, and semicentralized two-level coordination under partial observability \citep{xie2020semicentralized}; in industrial vision-language deployment, RoadState similarly formulates sequential lane-level map updating as domain-prior-guided autoregressive state estimation with cascaded model routing \citep{xia2026roadstate}.
Short-drama production shares this state-driven anatomy: characters, costumes, props, blocking, and camera relations form state $s_t$, shot language, reference conditioning, and generator route form action $a_t$, and tail frame $f_t$ exposes the rendered successor state --- pairing hierarchical memory with semicentralized director validation while replacing online policy-gradient rollouts with VLM judging, risk-gated routing, and memory consolidation.

\section{\system{} Framework}

Unlike prompt-to-clip pipelines (\emph{script} $\rightarrow$ \emph{prompt writing} $\rightarrow$ \emph{clip sampling} $\rightarrow$ \emph{manual review}), \system{} formulates short-drama generation as a state-driven production loop (Figure~\ref{fig:framework}): every shot applies a validated action to an explicit production state before GPU cost is paid and audits the rendered transition afterward.

\subsection{Production Terminology and Formulation}

Given a raw script $K$ (dialogue and stage directions without camera cues), an \emph{episode} divides into scene- or time-delimited \emph{acts}, beat-level \emph{storyboard groups}, and atomic single-call \emph{shots}, assembling into $T$ accepted clips $E = (c_1, \ldots, c_T)$. At shot $t$, the state and action are
\begin{align}
s_t &= (f_t,\, d_t), \label{eq:state}\\
a_t &= (l_t,\, r_t,\, g_t), \label{eq:action}
\end{align}
where $f_t$ is the accepted tail frame conditioning visual continuation, $d_t$ tracks structured state (off-screen characters, act costumes, prop ownership, camera axes), $l_t$ is storyboard shot language, $r_t$ the reference mode (character, costume, scene, standing-layout, or tail frame), and $g_t$ the generator route. Under an expensive, stochastic, and imperfectly obedient generator,
\begin{equation}
\begin{aligned}
c_t &\sim G_{g_t}(s_{t-1}, a_t), \\
s_t &= \big(\mathrm{Last}(c_t),\ \mathrm{Update}(d_{t-1}, c_t, a_t)\big),
\end{aligned}
\label{eq:transition}
\end{equation}
the successor state is verified from the rendered clip rather than copied from the prompt.

With episode review score $\operatorname{Eval}(E)$ and per-shot generation and repair cost $\operatorname{Cost}(a_t)$ under route $g_t$, \system{} optimizes:
\begin{equation}
J(a_{1:T}) = \operatorname{Eval}\big(E(a_{1:T})\big) \;-\; \lambda \sum_{t=1}^{T} \operatorname{Cost}(a_t), \label{eq:objective}
\end{equation}
\begin{equation}
\begin{aligned}
a_{1:T}^{\ast} &= \arg\max_{a_{1:T} \in \mathcal{A}_K} J(a_{1:T}) \\
&\quad \text{s.t.}\quad \risk(s_{t-1}, a_t) \le \delta \quad \forall t,
\end{aligned}
\label{eq:constraint}
\end{equation}
over storyboard-consistent sequences $\mathcal{A}_K$, pre-generation gate $\risk$ with threshold $\delta$, and quality--cost weight $\lambda$.
Rather than a gradient loss, $J$ guides heuristic pruning, risk gating, and bounded retries: the memory agent makes $s_t$ sufficient so consequences are predictable beforehand, the script and image agents restrict $\mathcal{A}_K$ to well-formed candidates, the video agent executes admitted transitions, and the director enforces Eq.~\eqref{eq:constraint} while writing realized outcomes into memory.

\subsection{Director Agent: Planning, Judging, and Updating}

The director agent orchestrates Eqs.~\eqref{eq:objective}--\eqref{eq:constraint} as planner and judge.
From script $K$ and state $s_{t-1}$, it dispatches per-shot tasks to the memory, script, and image agents and binds route $g_t$ --- matching motion complexity, multi-character load, and camera control to generator tier --- to form $a_t = (l_t, r_t, g_t)$.
Before execution, $\risk(s_{t-1}, a_t)$ checks continuity rules, parameter contracts, prompt--reference conflicts, and retrieved failure similarity; actions exceeding $\delta$ are rerouted via prompt rewrite ($l_t$), reference repair ($r_t$), variant fission, shot decomposition, or generator escalation ($g_t$).

After video execution returns $c_t$, the director gates acceptance:
\begin{align}
\mathrm{pass}_t &= C_{\mathrm{align}}(c_t, a_t) \wedge C_{\mathrm{state}}(c_t, s_{t-1}) \wedge C_{\mathrm{qual}}(c_t), \label{eq:judge}\\
e_t &= \mathrm{Attribute}(c_t, a_t, s_{t-1}), \label{eq:feedback}
\end{align}
where VLM judges verify action alignment ($C_{\mathrm{align}}$), state continuity against $s_{t-1}$ ($C_{\mathrm{state}}$), and visual usability ($C_{\mathrm{qual}}$), with human acceptance review.
Passing clips set $\mathrm{Last}(c_t)$ as the next tail frame; failures trigger $e_t$-guided bounded retries.
Every outcome writes back to memory: Eq.~\eqref{eq:transition} commits $d_t$, while failures and successful reroutes update attribution rules and repair strategies for subsequent $\risk$ gating.

\subsection{Memory Agent: Maintaining the Production State}

The memory agent maintains $d_t = (d^{\mathrm{L}},\, d^{\mathrm{S}}_t)$ across four state families: characters (identity, costume/makeup, position, facing), environment (dressing, lighting, spatial anchors), props (ownership, damage), and plot progression (beats, dialogue, emotional arcs).
To bound per-shot context while preserving cross-episode invariants, long-term memory $d^{\mathrm{L}}$ updates only at act boundaries while short-term state $d^{\mathrm{S}}_t$ updates per shot:
\begin{align}
d^{\mathrm{S}}_t &= \mathrm{Update}\big(d^{\mathrm{S}}_{t-1},\, c_t,\, a_t\big) && \text{(per shot)}, \label{eq:shot-update}\\
d^{\mathrm{L}} &\leftarrow \mathrm{Consolidate}\big(d^{\mathrm{L}},\, d^{\mathrm{S}}_{T_A}\big) && \text{(per act)}, \label{eq:consolidate}
\end{align}
where $T_A$ indexes the final shot of act $A$.
Initialized from $K$ with reusable character profiles, panoramic layouts, and camera axes, Eq.~\eqref{eq:shot-update} records what $c_t$ visually displays rather than what the prompt requested, preventing compounding drift, while Eq.~\eqref{eq:consolidate} promotes durable mutations (wardrobe changes, injuries, prop transfers, and verified repairs) into $d^{\mathrm{L}}$ and retires volatile intra-act coordinates.

\subsection{Script Agent: Shot Splitting, Description, and Reference Selection}

The script agent generates $l_t$ and selects $r_t$ in three passes per act.
First, it opens storyboard groups at six narrative boundaries --- dialogue turn changes, emotional peaks/reversals, action completions, scene switches, cast changes, or temporal jumps --- delineating beats within which continuity is inexpensive and across which space must be re-grounded.
Second, each group expands over eight structured shot fields (shot size, camera angle, movement, composition, actor blocking, action/expression, dialogue, and duration).
Third, continuity predicates on $d^{\mathrm{S}}_t$ assign $r_t$: tail-frame continuation under continuous action, standing-layout when re-grounding space (entry/exit, large blocking shift, or physical escalation), or scene fallback.

To avoid repetitive camera setups from generic prompting, the agent employs ScripterModel (Qwen3.6-27B), supervised fine-tuned on 6,600 reverse-engineered production pairs (with reasoning-chain traces for multi-character blocking) and optimized via GRPO \citep{shao2024deepseekmath} on ms-swift \citep{zhao2024swift} under a three-stage ($\sigma$) composite reward:
\begin{equation}
R_{\mathrm{sb}} \;=\; \sum_{k=1}^{8} w_k^{(\sigma)}\, r_k, \label{eq:reward}
\end{equation}
optimizing (1) \textit{deterministic validity} (JSON schema, duration, $\le$5.6 chars/words-per-second speech bounds, verbatim dialogue); (2) \textit{semantic grounding} against memory entities and plot beats; and (3) \textit{cinematographic quality} via LLM judges \citep{zheng2023llmjudge} penalizing abrupt shot-size cuts and broken audio--visual chains while rewarding camera richness and compact groups, without destabilizing objective $J$.

\subsection{Image Agent: Character, Scene, and Layout References}

The image agent realizes $r_t$ in Eq.~\eqref{eq:action}, rendering production state into reference set $\rho_t$ across three tiers --- persistent character portraits and scene panoramas from $d^{\mathrm{L}}$, act-level costume/makeup and re-lit backdrops, and plot-driven transient mutations from $d^{\mathrm{S}}$ (wounds, props, scene wear) --- alongside standing layouts.

\emph{Standing layouts.}
For storyboard groups that re-ground space, the agent synthesizes a standing layout $b_j$ establishing actor coordinates and camera perspectives.
Initialized from retrieved blocking templates or inferred 3D actor coordinates, successive layouts within an act update autoregressively across narrative beats:
\begin{equation}
b_j \;=\; \mathrm{Render}\big(b_{j-1},\ \mathrm{Desc}(b_{j-1}),\ \kappa_j\big), \label{eq:layout}
\end{equation}
where $b_{j-1}$ is the preceding layout image, $\mathrm{Desc}(b_{j-1})$ denotes its textual coordinate state stored in $d^{\mathrm{S}}$, and $\kappa_j$ is the script description of the subsequent action.
This autoregressive visual chain provides downstream video generation with explicit spatial anchors to crop or frame from, fundamentally eliminating cross-shot position jumps and 180-degree axis crossing in multi-character interactions.

\subsection{Video Agent: Executing the Transition}

The video agent executes the transition of Eq.~\eqref{eq:transition} as a deterministic execution tool rather than an autonomous planner.
All upstream decisions ($l_t$, $r_t$, $g_t$) are serialized before admission so the director risk-gates the exact model request; onboarding a new generator requires only a new serializer without altering upstream control logic.
At execution time, the agent rewrites $l_t$ into the routed generator's prompt idiom and injects references in a fixed priority --- identity always, at most one spatial anchor:
\begin{equation}
\rho_t \;=\; \{\mathrm{costume}\} \,\cup\,
\begin{cases}
\{\mathrm{layout}\} & r_t = \text{layout},\\
\{\mathrm{scene}\} & r_t = \text{scene},\\
\{f_{t-1}\} & r_t = \text{tail frame},\\
\emptyset & \text{otherwise},
\end{cases}
\label{eq:inject}
\end{equation}
where the costume reference pins appearance and makeup while the chosen anchor governs spatial or frame continuity (with the per-act scene image serving as fallback if a layout is stale).
The agent then calls $G_{g_t}$, caches $\mathrm{Last}(c_t)$ as the next tail frame, and stitches accepted clips with full provenance.

\section{Experiment}

The experiments evaluate three production questions: whether \system{} outperforms practical end-to-end alternatives under identical script budgets (Table~\ref{tab:main-comparison}), which production mechanisms account for the gain across 100 held-out acts (Table~\ref{tab:incremental-ablation}), and what latency--cost profile the workflow sustains.

\subsection{Experimental Setup and Metrics}

The main comparison uses 10 anonymized short-drama acts containing 170 shots.
Stratified from real production scripts rather than simplified single-actor clips, the acts cover two-person dialogue, multi-character confrontation, action conflict, emotional performance, and internal monologue; approximately half contain multiple interacting characters or explicit physical actions.
Each system receives the same semantic script and is evaluated under a zero-touch protocol: no human edits are allowed between input and episode assembly, and incomplete output is assigned Score 0.
The expanded ablation set contains 100 acts held out from ScripterModel training and long-term memory construction.

\begin{table*}[t]
\centering
\setlength{\tabcolsep}{4.8pt}
\begin{tabular}{lcccccccc}
\toprule
System & Good & Perfect & Continuity & Spatial & Physical & Asset & Time & Cost \\
\midrule
Magic AI$^\dagger$ & 68\% & 0\% & 48\% & 58\% & 78\% & 62\% & $\sim$90 min & $\sim$US\$15 \\
NamiStory pipeline$^\dagger$ & 74\% & 0\% & 58\% & 66\% & 80\% & 70\% & $\sim$90 min & $\sim$US\$15 \\
Seko$^\dagger$ & 86\% & 0\% & 72\% & 76\% & 84\% & 78\% & $\sim$105 min & $\sim$US\$10 \\
Xiaoyunque$^\dagger$ & 90\% & 20\% & 78\% & 82\% & 87\% & 84\% & $\sim$120 min & $\sim$US\$20 \\
\system{}$^\ddagger$ & 100\% & 40\% & 88\% & 85.4\% & 93.2\% & 84.6\% & $\sim$30 min & $\sim$US\$10 \\
\bottomrule
\end{tabular}
\caption{Production comparison on the 10-act evaluation set evaluated under blinded professional review. Good and Perfect denote end-to-end act-level production rates; continuity, spatial, physical, and asset columns report shot-level pass rates. $^\dagger$Competitor metrics reflect standardized zero-touch evaluations under identical semantic scripts, with reference images initialized via each platform's native asset workflow; timing and cost are estimated from representative end-to-end execution logs. $^\ddagger$\system{} reflects audited end-to-end production runs under the deployed configuration.}
\label{tab:main-comparison}
\end{table*}

\begin{table*}[t]
\centering
\setlength{\tabcolsep}{5.5pt}
\begin{tabular}{lccccccc}
\toprule
Incremental system & Good & Perfect & Storyboard & Continuity & Spatial & Asset & Attempts \\
\midrule
Direct prompt-to-video & 82\% & 22\% & 61\% & 58\% & 68\% & 49\% & 2.2 \\
+ ScripterModel & 88\% & 30\% & 72\% & 65\% & 72\% & 52\% & 2.0 \\
+ hierarchical memory & 90\% & 30\% & 75\% & 72\% & 78\% & 62\% & 1.8 \\
+ spatial reference strategy & 93\% & 36\% & 80\% & 78\% & 86\% & 68\% & 1.5 \\
+ pre-generation validation and routing & 94\% & 36\% & 84\% & 82\% & 88\% & 68\% & 1.4 \\
+ feedback update (full \system{}) & 96\% & 40\% & 85\% & 85\% & 88\% & 68\% & 1.3 \\
\bottomrule
\end{tabular}
\caption{Incremental ablation on 100 held-out acts using automated evaluation. Each row cumulatively adds one production mechanism to the preceding row.}
\label{tab:incremental-ablation}
\end{table*}

To evaluate production readiness, all generated acts were evaluated under a blinded review protocol by three professional drama crew reviewers (experienced in scriptwriting and continuity supervision).
System identities were masked and presentations were randomized.
Inter-rater reliability was measured using Fleiss' $\kappa = 0.79$, reflecting substantial agreement; final discrete ratings were determined by majority voting, with a senior director arbitrating any three-way divergence.
Professional continuity auditors were prioritized at the pilot gate because they penalize axis crossing, blocking jumps, and wardrobe drift more strictly than casual viewers; broader viewer-preference heterogeneity is evaluated during staged platform rollout.

The internal production rubric is compressed into three outcomes: Score 2 (\emph{Perfect}, ready for production release without manual intervention), Score 1 (\emph{Good}, semantically sound but requiring minor polish in acting, continuity, or camera work), and Score 0 (\emph{Poor}, critical breakdown in narrative continuity, identity stability, or incomplete generation).
Good Rate is the percentage of acts with score at least 1; Perfect Rate is the percentage with score 2.
For dimension-level analysis, we report shot-level pass rates for storyboard quality, cross-shot continuity, spatial plausibility, physical plausibility, and asset consistency.
Runtime is measured from script input to assembled 60-second output, and cost includes script, image, and video generation; commercial baselines were evaluated through their official public interfaces with native asset initialization under the same zero-touch protocol.

\subsection{Main Comparison on 10 Acts}

Table~\ref{tab:main-comparison} compares \system{} with Xiaoyunque, Seko, Magic AI, and the NamiStory pipeline on end-to-end production outcomes rather than isolated frame quality.
\system{} matches or slightly exceeds the strongest external platform on asset consistency while delivering substantially stronger cross-shot continuity and physical plausibility.

The comparison shows a mixed trade-off rather than a monotonic scaling trend.
Magic AI and the NamiStory pipeline complete faster than the other external baselines in the current audit but show weaker continuity and overall production quality.
Seko has a competitive cost near US\$10 and stronger camera-language behavior, but its end-to-end Perfect Rate remains below Xiaoyunque and \system{}.
Xiaoyunque provides the strongest external baseline and competitive asset scores, but at higher cost and latency.
\system{} achieves the strongest end-to-end result while reducing the standard workflow to approximately 30 minutes at an estimated cost of about US\$10, communicating operating trade-offs under representative execution profiles rather than vendor-independent billing audits.

\begin{figure*}[t]
\centering
\includegraphics[width=0.96\textwidth]{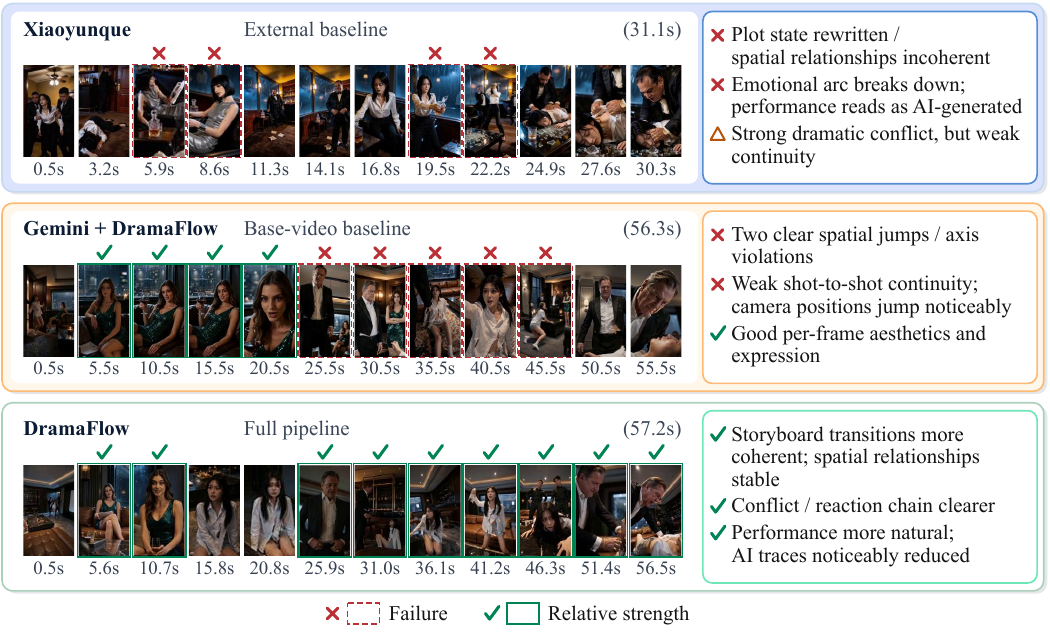}
\caption{Cross-system qualitative case study on a confrontation act. Frames are aligned by narrative beat, annotating representative continuity, spatial/axis, camera, and acting failures versus relative strengths across systems.}
\label{fig:case-study}
\end{figure*}

\subsection{Case Study: Cross-System Short-Drama Production}

Figure~\ref{fig:case-study} presents a qualitative comparison on the first act of a confrontation-oriented drama, aligning representative frames by narrative beat rather than absolute video time across Xiaoyunque (external baseline, 31.1s), \texttt{Gemini + DramaFlow} (base-video baseline without spatial state grounding, 56.3s), and the full \system{} pipeline (57.2s).
Each row traces the progression from setup to confrontation, reaction, escalation, and closing state, annotating representative spatial jumps, axis violations, camera jumps, and emotional-arc breakdowns versus relative strengths.

The purpose of this visualization is diagnostic: it makes visible how the same script is transformed by different production policies.
A local frame may appear visually plausible while the sequence still breaks because a character shifts position without a transition, the camera crosses the established axis, or the emotional state resets between shots; \system{} preserves narrative and physical sequence coherence through explicit state variables and standing-layout anchors.

\subsection{Incremental Ablation on 100 Acts}

To measure the contribution of each production mechanism (Table~\ref{tab:incremental-ablation}), we add components cumulatively to a direct prompt-to-video baseline while keeping the 100 scripts, downstream video generator, and stricter automated evaluator fixed.
The sequence follows production dependencies: first improve storyboard language, then preserve state, render spatial references, validate and route before generation, and finally write observed outcomes back into memory.

The ablation is intentionally non-monotonic.
ScripterModel produces the first clear gain in storyboard coverage and continuity, whereas adding memory alone improves spatial and asset scores without shifting act-level Perfect Rate.
Spatial references then recover blocking and scene grounding, while pre-generation validation lowers average attempts and continuity errors before feedback updates yield the final Perfect-Rate gain by reusing verified repairs across acts.

\section{Early Deployment and Path to Scale}

\system{} operates as a service-oriented production workflow across two coupled paths sharing the same state schema.
The offline path curates approximately 8,000 reverse-engineered acts and 140K shot-level samples, trains ScripterModel on 6,600 reviewer-approved pairs, validates rules, and consolidates verified failure and repair cases into the memory library.
The online path ingests raw scripts, retrieves or renders visual references, validates each state transition, routes video generation, caches accepted tail frames, and assembles clips with provenance, allowing operators to edit local costume, prop, or blocking states without rebuilding episode context.

In early deployment beyond the 10-act pilot, generated dramas and state-driven modules serve two user groups separate from the development team: in-house short-drama directors and continuity editors in the Baidu App content workflow, and external independent creators on the public Wizstar creation platform \citep{wizstar2026}.
State reuse, reference caching, and selective validation compress the sequential two-hour external workflow to an operating point of approximately 30 minutes and US\$10 per 60-second output (or $\sim$60 minutes and US\$20 under a 2:1 high-sampling budget), omitting proprietary episode volume, user identifiers, and billing traffic.

\emph{Failures, Boundaries, and Path to Scale.}
Prior to full \system{} integration, an internal ten-act baseline audit without standing-layout chaining or closed-loop state feedback reached a 100\% Good Rate but only a 30\% Perfect Rate (with 22.9\% spatial and 45.3\% asset first-pass shot rates); early trials likewise ruled out prompt-only continuity, updating state from requested prompts rather than rendered tail frames, and un-gated post-hoc retries that exhausted GPU budgets on multi-character shots (Table~\ref{tab:incremental-ablation}).
In live workflows, two failure boundaries still require operator intervention and manual clip repair: (1) intense multi-character physical combat under heavy mutual occlusion, where pose and identity bindings entangle, and (2) fine-grained hand--prop interactions (e.g., exchanging small objects).
Transitioning from early deployment toward the 10,000-episode/day target capacity centers on automated cross-episode asset governance for multi-act seasons, calibrating routing thresholds ($\delta, \lambda$) from operator logs, and coupling crew-level gating with downstream viewer-retention A/B testing.

\section{Conclusion}
We presented \system{}, a state-driven multi-agent pipeline for industrial short-drama video production.
The system treats characters, scenes, costumes, props, blocking, and camera relations as explicit production state rather than leaving them implicit in prompt text.
Coordinating memory, script, image, and video agents, the director validates state transitions before GPU cost is spent and consolidates observed clip outcomes back into memory after each shot.
The 10-act blinded crew pilot reaches a 100\% Good Rate and a 40\% Perfect Rate, while the 100-act incremental ablation isolates the cumulative value of ScripterModel, hierarchical memory, spatial references, pre-generation routing, and feedback updates.
Integrated into the Baidu App content workflow and the public Wizstar creation platform ($\sim$30 minutes and $\sim$US\$10 per 60-second output), \system{} demonstrates that industrial video generation requires a bounded state--action loop: creative variation is useful only when the production state remains observable, editable, and recoverable.

\bibliography{references}

\end{document}